\documentclass[11pt,a4paper]{article}
\usepackage[T1]{fontenc}
\usepackage[utf8]{inputenc}
\usepackage[english]{babel}

\usepackage{mathptmx,microtype}
\usepackage[margin=27mm,bottom=28mm]{geometry}
\usepackage{amsmath,amssymb,amsthm,titlesec,xcolor}
\definecolor{link}{RGB}{20,70,102}
\usepackage[colorlinks=true,linkcolor=link,citecolor=link,urlcolor=link,
            pdfdisplaydoctitle=true,bookmarksnumbered=true]{hyperref}
\newcommand{\LetterTitle}{Identically conserved gravitational tensors need not be variational}
\newcommand{\AuthorNames}{Alberto Navarro and José Navarro}
\title{\LetterTitle}
\author{\AuthorNames}
\date{}
\hypersetup{pdftitle={\LetterTitle},pdfauthor={\AuthorNames},
  pdfsubject={Local metric actions and identically conserved field equations},
  pdfkeywords={Noether identities, Takens' problem, inverse problem of the calculus of variations, gravitational field equations}}
\titleformat{\section}{\normalfont\large\bfseries}{\thesection.}{.45em}{}
\titlespacing*{\section}{0pt}{1.0\baselineskip}{.5\baselineskip}
\titleformat{\paragraph}[runin]{\normalfont\itshape}{}{0pt}{}
\titlespacing*{\paragraph}{0pt}{.6\baselineskip}{.5em}
\newtheorem{theorem}{Theorem}[section]
\newtheorem{proposition}[theorem]{Proposition}
\newtheorem{lemma}[theorem]{Lemma}

\newcommand{\dd}{\mathrm{d}}
\newcommand{\dtot}{\mathrm{d}_{\mathrm{tot}}}
\newcommand{\Lie}{\mathcal L}
\newcommand{\HH}{\mathcal H}
\newcommand{\dvol}{\mathrm{d}V_g}
\newcommand{\bx}{\Box}
\newcommand{\tr}{\operatorname{tr}}
\newcommand{\doi}[2]{\href{https://doi.org/#1}{#2}}
\newcommand{\ax}[1]{\href{https://arxiv.org/abs/#1}{arXiv:#1}}
\newcommand{\email}[1]{\href{mailto:#1}{\texttt{#1}}}
\begin{document}
\begin{center}
  {\LARGE\bfseries Identically conserved gravitational tensors\\[2pt]
   need not be variational\par}
  \vspace{.8em}
  {\large Alberto Navarro$^{a}$ \quad and \quad José Navarro$^{b}$\par}
  \vspace{.45em}
  {\small
  $^{a}$Departamento de Matemática Aplicada, Universidad Politécnica de Madrid, Madrid, Spain\\
  $^{b}$Departamento de Matemáticas, Universidad de Extremadura, Badajoz, Spain\\[3pt]
  \email{alberto.navarro@upm.es}\qquad \email{navarrogarmendia@unex.es}\par}
\end{center}
\begin{abstract}
\noindent
Every identically conserved natural symmetric two-tensor of the metric
is known to be locally variational through third differential order.
Contrary to published claims, this converse to Noether's second theorem
fails at higher order. We answer Takens' problem for metrics in the
negative by constructing, in every dimension $D\ge2$ and every signature,
a tensor of order $4D+3$ that fails the Helmholtz conditions even within
a conformal class. Around four-dimensional Minkowski space, the
correction first appears at eighth order in the metric perturbation
and vanishes to all orders on formal vacuum solutions.
\end{abstract}

\section{Introduction}

By Noether's second theorem, a diffeomorphism-invariant metric action
gives identically conserved field equations. Consider the converse for
a correction to Einstein's equations,
\begin{equation}\label{eq:gravity}
 G_{\mu\nu}+\Lambda g_{\mu\nu}+\lambda E_{\mu\nu}(g)=\kappa T_{\mu\nu},
 \qquad \nabla^\mu E_{\mu\nu}\equiv0 .
\end{equation}
The identity $\nabla^\mu E_{\mu\nu}\equiv0$ ensures compatibility with matter conservation. The question is: must $E$ be the metric variation of a local action?

Deser and Pang \cite{DP} reviewed this question. Subsequently, Deser 
claimed to prove the converse in two dimensions \cite{Deser2} and
then in every dimension \cite{Deser}. Our Theorem~\ref{th:main} disproves both claims by providing a counterexample within the class of tensors considered in each paper. We also identify in Section~\ref{sec:discussion} the gaps in the respective arguments.


From a mathematical perspective, this question is the metric case of Takens’ problem \cite{Takens}, recorded as open by Anderson \cite[p.~200]{AndersonSurvey}. Positive results in this direction include Lovelock’s second-order classification \cite{Love1,Love2}, its refinement without the symmetry assumption \cite{Navarro}, and the third-order variationality theorem of Anderson and Pohjanpelto \cite[Theorem~1]{AP}.


Write $\bx=\nabla^\mu\nabla_\mu$ and normalise scalar curvature by
$R=D(D-1)K$ for constant sectional curvature $K$. Put
\begin{equation}\label{eq:invariants}
 u_i=\bx^{i-1}R\quad (1\le i\le D),\qquad v=\bx^D R,\qquad
 \dd u_1\wedge\cdots\wedge\dd u_D=J\, \Omega_g ,
\end{equation}
where $\Omega_g$ is a locally oriented volume form. A natural tensor depends
smoothly on a finite jet of the metric, is defined on all jets of the given
signature and commutes with every local diffeomorphism.

\begin{theorem}\label{th:main}
For every $D\geq2$ and every signature there exists an identically conserved
natural symmetric tensor $E_{\mu\nu}$ of differential order $4D+3$.
It is polynomial in the derivatives of the metric at fixed $g(x)$ and
homogeneous of weight $-2D(D+3)$ under $g\mapsto c^2g$.
On the dense open set $J\ne0$ its Helmholtz conditions fail already
for conformal variations. No finite-order local metric Lagrangian, even
one with explicit coordinate dependence, gives $E$ on any nonempty open
set of metric jets.
\end{theorem}

This is an existence result. In $D=4$, the differential order of $E_{\mu\nu}$ is 19, whereas the total number of derivatives of the metric in each monomial is 58. Thus, for a dimensionless metric, the coupling constant $\lambda$ has physical dimension $[\lambda]=\mathrm{length}^{56}$. Moreover, $E_{\mu\nu}$ vanishes on any open set where the $u_i$ are functionally dependent. This includes regions of constant scalar curvature and connected regions admitting a nontrivial Killing field, irrespective of the presence of matter. We do not establish well-posedness for $\lambda\ne0$.

\section{Construction of the conserved tensor}

\paragraph{Variations and conservation.}
On a coordinate ball, associate to a symmetric tensor $S(g)$ the
one-form on compactly supported metric variations $h_{\mu\nu}=\delta g_{\mu\nu}$
\begin{equation}\label{eq:alpha}
 \mathcal A^S_g(h)=\int S^{\mu\nu}h_{\mu\nu}\,\dvol,\qquad
 \dvol=\sqrt{|\det g|}\,\dd^D x .
\end{equation}
Here $\dd$ denotes space-time differentiation and $\delta$ the exterior
derivative on the space of metrics. On an
open set $\mathcal U$ of metric jets, local variationality means that
$\mathcal A^S=\delta\int L(x,j^N g)$ for some finite-order density $L$,
for every metric whose jets lie in $\mathcal U$ and every compactly
supported variation. A natural source need not have a natural Lagrangian
even if it has a local one. For instance, on oriented
three-manifolds the Cotton tensor comes from a gravitational Chern--Simons
density, although no natural density gives it
\cite[p.~193]{AndersonSurvey}.

For a compactly supported vector field $X$, put $\widehat X_g=\Lie_Xg$.
Integration by parts gives
\begin{equation}\label{eq:orbit}
 \iota_{\widehat X}\mathcal A^S=-2\int X^\nu\nabla^\mu S_{\mu\nu}\,\dvol .
\end{equation}
If $S$ is natural, pullback by the flow of $X$ preserves the pairing,
so $\Lie_{\widehat X}\mathcal A^S=0$. If it is also conserved, Cartan's
formula yields
\[
 \iota_{\widehat X}\delta\mathcal A^S=
 \Lie_{\widehat X}\mathcal A^S-\delta(\iota_{\widehat X}\mathcal A^S)=0 .
\]
Thus $\mathcal A^S$ is basic, meaning invariant and zero along
diffeomorphism orbits. This leaves $\delta\mathcal A^S$ on two transverse
variations undetermined \cite[Eqs.~(17), (22)]{DP}.
The Helmholtz conditions express $\delta\mathcal A^S=0$ after integration
by parts \cite{Bicomplex}. We need only their necessity, which follows
by commuting two variations of an action.

\paragraph{A general construction.}
For the moment let $v,u_1,\ldots,u_D$ be arbitrary natural scalars.
Write $P_Fh=\delta_h F$ and let $P_F^*$ denote its formal adjoint for
the metric pairings and $\dvol$. In $\omega=\dd u_1\wedge\cdots\wedge\dd u_D$
replace the $i$th factor by $\dd v$, leaving its position unchanged, to
obtain $\omega_i$. The ratios $J=\omega/\Omega_g$ and $J_i=\omega_i/\Omega_g$
are pseudoscalars, changing sign on reversal of orientation.

\begin{proposition}\label{prop:general}
For every natural pseudoscalar $\Phi$ the one-form
\begin{equation}\label{eq:source}
 \alpha^\Phi_g(h)=\int\Phi\left((P_vh)\,\omega-
          \sum_{i=1}^{D}(P_{u_i}h)\,\omega_i\right)
\end{equation}
is basic. Through \eqref{eq:alpha} it defines the conserved natural tensor
$E_\Phi=P_v^*(\Phi J)-\sum_iP_{u_i}^*(\Phi J_i)$.
For $g_{s,t}=g+sh+tk$ in positively oriented coordinates,
\begin{equation}\label{eq:curl}
 (\delta\alpha^\Phi)_g(h,k)=
 \left.\int\frac{\partial(\Phi,v,u_1,\ldots,u_D)}
                 {\partial(s,t,x^1,\ldots,x^D)}\,\dd^D x\right|_{s=t=0},
\end{equation}
where the quotient denotes a Jacobian determinant.
\end{proposition}

\begin{proof}
For $h=\Lie_Xg$, naturality gives $P_Fh=\dd F(X)$. Contracting
$\dd v\wedge\omega=0$ with $X$ gives
$\dd v(X)\omega=\sum_i\dd u_i(X)\omega_i$. Thus the integrand in
\eqref{eq:source} vanishes along every orbit. The products $\Phi J$
and $\Phi J_i$ are scalars, so taking adjoints gives a natural tensor
independent of orientation. Equation~\eqref{eq:orbit} proves conservation.

Let $\dtot$ differentiate in space-time and both parameters. Decompose
\[
 \beta=\Phi\,\dtot v\wedge\dtot u_1\wedge\cdots\wedge\dtot u_D
 =\dd s\wedge\beta_s+\dd t\wedge\beta_t+
   \dd s\wedge\dd t\wedge\beta_{st}.
\]
Moving $\dd s$ from the $i$th $u$-factor to the front gives $(-1)^i$.
Moving $\dd v$ into the vacated slot gives $(-1)^{i-1}$, hence the minus
sign in \eqref{eq:source}. Thus $\int\beta_s=\alpha^\Phi_{g_{s,t}}(h)$
and similarly for $t,k$. The $\dd s\wedge\dd t$ coefficient of
$\dtot\beta$ is $\partial_s\beta_t-\partial_t\beta_s+\dd\beta_{st}$.
The exact term integrates to zero by compact support. On the other hand,
$\dtot\beta=\dtot\Phi\wedge\dtot v\wedge\dtot u_1\wedge\cdots\wedge\dtot u_D$,
which gives \eqref{eq:curl}.
\end{proof}

\paragraph{Intrinsic coordinates.}
Where $J\ne0$, choose a patch on which $u=(u_1,\ldots,u_D)$ gives
intrinsic coordinates in the sense of Komar and Bergmann--Komar
\cite{Komar,BK}. Orient the patch by $u$, so $J>0$, and use this
orientation to evaluate $\Phi$. Let $q=v\circ u^{-1}$ and
$p=\Phi\circ u^{-1}$. For variations supported in the patch,
Cramer's rule gives
\[
 (\delta_h q)\circ u=P_vh-\sum_i(J_i/J)P_{u_i}h .
\]
Changing variables and taking both variations at fixed $u$ gives
\begin{equation}\label{eq:pq}
 \alpha^\Phi(h)=\int p\,\delta_h q\,\dd^D u,\qquad
 \delta\alpha^\Phi(h,k)=
 \int(\delta_h p\,\delta_k q-\delta_k p\,\delta_h q)\,\dd^D u .
\end{equation}
This is the familiar form $p\,\delta q$. If $p$ depends only on $u,q$,
a primitive in $q$ yields a local action. For instance, on oriented
metrics $\Phi=1$ gives $\delta\int v\,\omega$.
For $\Phi=J$ the factor records the volume in intrinsic coordinates,
$\Omega_g=J^{-1}\dd^D u$. Formula~\eqref{eq:source} extends across
$J=0$ without division.

\paragraph{The conserved tensor.}
For \eqref{eq:invariants} set $\Phi=J$ and $\alpha=\alpha^J$.
Proposition~\ref{prop:general} gives
\begin{equation}\label{eq:tensor}
 \boxed{\displaystyle E=P_v^*(J^2)-\sum_{i=1}^{D}P_{u_i}^*(JJ_i).}
\end{equation}
Let $\chi=\operatorname{sgn}\det g$. Then $J^2=\chi\det
(\langle\dd u_i,\dd u_j\rangle_g)$. Replacing row $i$ by
$(\langle\dd v,\dd u_j\rangle_g)_j$ gives $JJ_i$ with the same sign.
These Gram determinants make polynomiality in the positive-order
metric derivatives manifest. For a test scalar $w$ the adjoints obey
\begin{align}
 (P_R^*w)_{\mu\nu}
 &=\nabla_\mu\nabla_\nu w-g_{\mu\nu}\bx w-wR_{\mu\nu},\label{eq:PR}\\
 (P_{\bx F}^*w)_{\mu\nu}
 &=(P_F^*(\bx w))_{\mu\nu}+\nabla_{(\mu}w\,\nabla_{\nu)}F
 -\tfrac12g_{\mu\nu}\nabla_\rho(w\nabla^\rho F).\label{eq:Pbox}
\end{align}
Parentheses denote symmetrisation with a factor $1/2$. We use
$[\nabla_\mu,\nabla_\nu]X^\rho=R^\rho{}_{\sigma\mu\nu}X^\sigma$
and $R_{\sigma\nu}=R^\rho{}_{\sigma\rho\nu}$. Equation~\eqref{eq:PR}
is the adjoint of the scalar curvature variation. For \eqref{eq:Pbox}
vary $\int w\bx F\,\dvol=-\int\langle\dd w,\dd F\rangle_g\,\dvol$
with $w$ fixed and subtract the volume variation on the left.

Under $g\mapsto c^2g$ the weights of $u_i,v,J$ are $-2i,-2D-2,-D(D+2)$.
Scaling $h$ by $c^2$ in \eqref{eq:alpha} and \eqref{eq:source}
gives $E(c^2g)=c^{-2D(D+3)}E(g)$. For the dilation $x\mapsto cx$,
the metric with components $g_{\mu\nu}(cx)$ is $c^{-2}$ times
the pullback of $g$. Its tensor at the origin therefore scales as
$c^{2D(D+3)+2}$. Since $\partial^k g$ contributes $c^k$, this
exponent counts the total number of derivatives in each monomial.

\section{Failure of local variationality}

\paragraph{Proof of Theorem~\ref{th:main}.}
Put $m=4D+3$. The orders of $J,J_i$ are at most $2D+1,2D+3$,
respectively. Apply \eqref{eq:Pbox} once to $v=\bx u_D$.
The input $\bx(J^2)$ of $P_{u_D}^*$ and every $JJ_i$ have order
at most $2D+3$. The coefficients of $P_{u_i}$ use jets through order $2i$.
Its adjoint applies up to $2i$ derivatives to their products with the input.
The remaining terms in \eqref{eq:Pbox} have order at most $2D+2$.
Thus $\operatorname{ord}E\le m$. We prove equality by computing a
single component of the Helmholtz operator.

\paragraph{The conformal Helmholtz test.}
Take $h=fg$ and $k=\ell g$ at the base metric and hold these two
tensors fixed when differentiating. Put $\rho=\sqrt{|\det g|}$ and
\begin{equation}\label{eq:L}
 L_g f=\rho^{-1}g_{\mu\nu}\delta_{fg}(\rho E^{\mu\nu}),\qquad
 (\delta\alpha)_g(fg,\ell g)=\int f\,\HH_g\ell\,\dvol,\qquad
 \HH_g=L_g^*-L_g .
\end{equation}
Indeed, the two variations give $\int(\ell L_g f-fL_g\ell)\,\dvol$.
The entire density is varied. The scalar operator $\HH_g$ is
skew-adjoint, so its order, if nonzero, is odd.

Write $\sigma_j$ for the degree-$j$ symbol obtained from the terms
of order $j$ by replacing $\partial_\mu$ by $\xi_\mu$. In
\eqref{eq:curl} the integrand divided by $\dvol$ is a bidifferential
expression
$\sum C_{I K}(\partial^I f)(\partial^K\ell)$, of total order
$\max(|I|+|K|)$ over nonzero coefficients. Integrating a summand
against $\dvol$ transfers its derivatives off $f$ and gives the operator
\[
 \ell\longmapsto(-1)^{|I|}\rho^{-1}
    \partial^I(\rho C_{I K}\partial^K\ell).
\]
Its order is at most $|I|+|K|$. Equality requires every transferred
derivative to hit $\ell$.

Set $Af=\delta_{fg}J$ and $Bf=\delta_{fg}v$. Their orders are
at most $2D+1$ and $2D+2$, while $\delta_{fg}u_i$ has order at
most $2D$. Thus only the two parameter derivatives on $J,v$ can
reach total order $m$ in \eqref{eq:curl}. Their contribution is
\[
 \int J\big((Af)(B\ell)-(A\ell)(Bf)\big)\,\dvol .
\]
It follows that $\HH_g=A^*JB-B^*JA$ modulo order $m-1$.
Writing $a=\sigma_{2D+1}(A)$ and $b=\sigma_{2D+2}(B)$, the opposite
parities give
\begin{equation}\label{eq:symbol}
 \sigma_m(\HH_g)(\xi)=-2J\,a(\xi)b(\xi),\qquad
 \sigma_m(L_g)(\xi)=J\,a(\xi)b(\xi).
\end{equation}
The second equality uses \eqref{eq:L} and $\operatorname{ord}L_g\le m$.

Now $\delta_{fg}R=(1-D)\bx f-fR$, and varying $\bx$ on a fixed
function differentiates $f$ at most once. With
$Q(\xi)=g^{\mu\nu}\xi_\mu\xi_\nu$, the degree-$2i$ symbol of
$f\mapsto\delta_{fg}u_i$ is $(1-D)Q(\xi)^i$. Only $\dd u_D$
can contribute to $a$ at order $2D+1$. Hence
\begin{equation}\label{eq:ab}
 a(\xi)=(1-D)Q(\xi)^D
 \frac{\dd u_1\wedge\cdots\wedge\dd u_{D-1}\wedge\xi}{\Omega_g},
 \qquad b(\xi)=(1-D)Q(\xi)^{D+1}.
\end{equation}
Where $J\ne0$, the wedge in $a$ is a nonzero linear function of
$\xi$. As $Q$ is a nonzero polynomial in every signature,
$\sigma_m(\HH_g)$ is nonzero there. In any such patch choose
$\ell$ of compact support with $f=\HH_g\ell\ne0$. Then
$(\delta\alpha)_g(fg,\ell g)=\int f^2\,\dvol>0$.
This also proves that the restriction to the conformal class fails the test.

\paragraph{A test metric and density of the obstruction.}
For signs $\eta_j=\pm1$ of the prescribed signature set
\begin{equation}\label{eq:test}
 \bar g=\sum_{j=1}^D\eta_j(\dd x^j)^2,\qquad
 g_\varepsilon=e^{\varepsilon\phi}\bar g,\qquad
 \phi=\sum_{j=1}^D\frac{(x^j)^{2j+1}}{(2j+1)!}.
\end{equation}
At $\bar g$ we have $\delta_{\phi\bar g}u_i=(1-D)\bx_{\bar g}^{\,i}\phi$.
At the origin only the term $j=i$ survives one further derivative, so
\begin{align}
 \dd u_i(g_\varepsilon)&=\varepsilon(1-D)\eta_i^{\,i}\,\dd x^i
   +O(\varepsilon^2),\label{eq:coframe}\\
 J(g_\varepsilon)&=\varepsilon^D(1-D)^D\prod_{i=1}^D\eta_i^{\,i}
   +O(\varepsilon^{D+1}).\label{eq:Jac}
\end{align}
Here $\eta_i^{\,i}$ is the $i$th power of the sign $\eta_i$, with no
summation in \eqref{eq:coframe}. Thus $J\ne0$ for small nonzero
$\varepsilon$. A linear change of coordinates realises any prescribed
metric value of this signature. In each fibre over that value, $J$ is
therefore a nonzero polynomial in the derivative jets. Its nonvanishing
set is open and dense, also after passage to higher jets. Every nonempty
open jet domain meets this set. Equations~\eqref{eq:L}--\eqref{eq:ab}
give the matching lower bound $\operatorname{ord}E\ge m$ and rule out
a local action on such a domain.\hfill$\blacksquare$

For $\lambda\ne0$, a local action for the left side of \eqref{eq:gravity}
would yield one for $E$ by subtracting the appropriately normalised
Einstein--Hilbert action with cosmological term and dividing by $\lambda$.

\section{Discussion}\label{sec:discussion}

\paragraph{The converse in Refs.~\cite{Deser2,Deser}.}
The Gram determinants and \eqref{eq:PR}--\eqref{eq:Pbox} show that
\eqref{eq:tensor} is parity even and polynomial in $g$, $g^{-1}$,
curvature and its covariant derivatives. In $D=2$, $R_{\mu\nu}=
\tfrac12 Rg_{\mu\nu}$, so only $g$, $R$ and derivatives of $R$ are
needed. The tensor thus lies in the class considered in
\cite{Deser2} for $D=2$ and in \cite{Deser} for general $D$.
The conclusion that every conserved tensor of this class is variational
fails in every dimension $D\ge2$.

In \cite[Sec.~2]{Deser2} the splitting into $g_{\mu\nu}Q$ and terms
with both free indices on derivatives of $R$ is assumed unique
(“The $g_{\mu\nu}Q$ term is unambiguous”). In \eqref{eq:tensor},
however, \eqref{eq:Pbox} with $F=\bx R$ and $w=J^2$ contributes
$-\tfrac12 vJ^2g_{\mu\nu}$. For $X=\dd R$ and $Y=\dd\bx R$ the
cofactor identity gives
\begin{equation}\label{eq:overlap}
 J^2g_{\mu\nu}=\chi\big[
 Y^2 X_\mu X_\nu+X^2Y_\mu Y_\nu
 -2(X\cdot Y)X_{(\mu}Y_{\nu)}\big].
\end{equation}
Thus the same term belongs to both classes, even without dividing by $J$.

In \cite[Sec.~3, Eqs.~(1)--(2)]{Deser} the correction to a scalar
projector is restricted to $g_{\mu\nu}U+R_{\mu\nu}V$ for scalars $U,V$.
The argument leaves mixed cases aside after Eq.~(5), as acknowledged
in the conclusion (“I have only treated one, if generic, case”).
The restriction misses mixed terms such as
$\nabla_{(\mu}(J^2)\nabla_{\nu)}u_D$ in \eqref{eq:Pbox}.
By \eqref{eq:orbit} and naturality,
$2\nabla^\mu(P_F^*w)_{\mu\nu}=-w\partial_\nu F$, whence
\[
 2\nabla^\mu E_{\mu\nu}=-J^2\partial_\nu v+
             \sum_i JJ_i\partial_\nu u_i=0 .
\]
None of the $D+1$ summands in \eqref{eq:tensor} is identically
conserved on its own. At fixed $\dd u_i$ with $J\ne0$, varying the
metric derivatives of order $2D+3$ prescribes $\dd v$ freely, since the
covectors $b(\xi)\xi$ from \eqref{eq:ab} span the cotangent space.
Taking $\dd v=\sum_i\dd u_i$ gives $J_i=J$ for every $i$, so all
individual divergences are nonzero and cancel by alternation. Hansen
\cite[pp.~10--14]{Hansen} had already questioned the decompositions
in \cite{DP,Deser2,Deser}.

\paragraph{Related inverse problems.}
For a scalar counterexample see \cite[pp.~198--199]{AndersonSurvey}
and for related results \cite{AP1,AP2,APV}. Minors also occur for
translations \cite[Sec.~5, Example~1]{Poh} and gauge symmetries
\cite[Example~8]{MPV}. Here \eqref{eq:symbol} shows that the obstruction
survives replacing independent fields by invariants of one metric.

\paragraph{Symmetries and weak fields.}
If $J\equiv0$ on an open set, both $J^2$ and $JJ_i$ vanish there,
hence $E=0$ by \eqref{eq:tensor}. A nontrivial Killing field on a
connected region is nonzero on a dense subset, since its one-jet
determines it along geodesics. It annihilates $u_i,v$, so $J,J_i$
vanish everywhere by continuity. Both products $J^2,JJ_i$ are at least
quadratic in a perturbation. Thus $E$ and its first variation vanish
on stationary, axisymmetric or homogeneous backgrounds.

For $g_\varepsilon=\bar g+\varepsilon h+O(\varepsilon^2)$ suppose
the background differentials $\dd u_i,\dd v$ have rank at most $r$
throughout the patch. Each determinant needs $D-r$ or more perturbed
factors. As the adjoints differentiate only in space-time,
$E=O(\varepsilon^{2(D-r)})$. In a spatially homogeneous four-dimensional
cosmology $r\le1$, giving $E=O(\varepsilon^6)$ even for inhomogeneous
perturbations. Constant scalar curvature gives $r=0$ and
\begin{equation}\label{eq:order}
 E(g_\varepsilon)=O(\varepsilon^{2D}).
\end{equation}

In flat Cartesian coordinates set $\bx_0=\bx_{\bar g}$,
$\Pi_{\mu\nu}=\partial_\mu\partial_\nu-\bar g_{\mu\nu}\bx_0$ and
$R_a=\bx_0^a R^{[1]}[h]$, where $R^{[1]}$ is linearised scalar
curvature. The coefficients $j,j_i$ of $\varepsilon^D$ in $J,J_i$
are the determinants formed with $u_i=R_{i-1}$, $v=R_D$ and the
background volume. Evaluating \eqref{eq:PR}--\eqref{eq:Pbox} at
$\bar g$ gives the coefficient of $\varepsilon^{2D}$,
\begin{equation}\label{eq:projector}
 E^{[2D]}_{\mu\nu}[h]=\Pi_{\mu\nu}\left[
 \bx_0^{\,D}(j^2)-\sum_{i=1}^{D}\bx_0^{\,i-1}(j j_i)\right].
\end{equation}
In $D=2$ let $[a,b]=\epsilon^{\mu\nu}\partial_\mu a\,\partial_\nu b$
with $\epsilon^{12}=1$ in oriented orthonormal coordinates. Then
\begin{equation}\label{eq:two}
 E^{[4]}_{\mu\nu}=\Pi_{\mu\nu}\big[
   \bx_0^2([R_0,R_1]^2)-[R_0,R_1][R_2,R_1]
   -\bx_0([R_0,R_1][R_0,R_2])\big].
\end{equation}

\begin{lemma}\label{lem:sharp}
The flat-space coefficient \eqref{eq:projector} is nonzero and nonvariational.
\end{lemma}
\begin{proof}
Expand the one-form \eqref{eq:alpha} for $S=E$ in homogeneous
degrees of the metric perturbation, keeping its argument fixed.
By \eqref{eq:order}, $\alpha^{[n]}=0$ for $n<2D$ and
$\alpha^{[2D]}$ pairs \eqref{eq:projector} with that argument using
$\bar g$. Exterior differentiation lowers the homogeneous degree by one.
If \eqref{eq:projector} were zero or variational, then
$\delta\alpha^{[2D]}=0$ and $\delta\alpha$ would start at degree
at least $2D$. Evaluating on $fg_\varepsilon,\ell g_\varepsilon$
cannot lower that degree. But at the origin of \eqref{eq:test} for
$\xi=\dd x^D$, Eqs.~\eqref{eq:ab}--\eqref{eq:Jac} give nonzero
leading coefficients of degrees $D,D-1,0$ for $J,a,b$, respectively.
Thus \eqref{eq:symbol} has a nonzero term of degree $2D-1$,
a contradiction.
\end{proof}

In four dimensions the first generic correction about Minkowski space
is therefore of degree eight off shell. Theorem~\ref{th:main} establishes
the existence of tensors that Deser \cite[Sec.~3]{Weak} considered
unlikely. His physical objection concerns the loss of Poincaré
generators. Equation~\eqref{eq:projector} is nonlinear in the linearised
curvature, so the free equations retain the usual Einstein generators.
Whether the interacting theory admits such generators remains unresolved.

\paragraph{Vacuum and trace-free matter.}
For $D>2$ and fixed couplings, consider formal power series in
$\varepsilon$ about an Einstein vacuum or a solution of Einstein's
equations with trace-free matter. Assume the same matter equations
and $\tr_g T=0$ throughout the family, as for Maxwell theory in $D=4$.
Taking the trace of \eqref{eq:gravity} gives
\begin{equation}\label{eq:trace}
 R-\frac{2D\Lambda}{D-2}=\frac{2\lambda}{D-2}\tr_g E .
\end{equation}
If the left side is $O(\varepsilon^k)$, then all $\dd u_i,\dd v$
are $O(\varepsilon^k)$ since $\bx_g$ annihilates constants.
The determinant argument gives $E=O(\varepsilon^{2Dk})$.
Starting with $k=1$ and iterating \eqref{eq:trace} forces $E$ to
vanish to every order. Conversely, every solution of Einstein's
equations with trace-free stress tensor has constant $R$ and solves
the modified equations exactly. The formal solution sets about these
backgrounds coincide. Other branches are not excluded.

\paragraph{Scope and open questions.}
This Letter proves existence in every signature and determines the
weak-field behaviour of \eqref{eq:tensor}. In a companion paper
\cite{Companion} we will report on constructions of differential
orders five for $D\ge4$, six for $D=3$ and eight for $D=2$,
and address whether eight is optimal on surfaces.
For $D\ge3$ we will use $u_i=\tr((g^{-1}\operatorname{Ric})^i)$ and take
$v$ to be the squared Weyl tensor for $D\ge4$ or $|\dd R|_g^2$ for
$D=3$. The surface triple is $(K,\tfrac12|\dd K|_g^2,\bx K)$,
$K=R/2$. In $D=2$ Deser and Pang \cite[Sec.~3]{DP} report that the
converse holds for tensors of differential order at most six.
Our order-eight example lies outside this range.
These refinements play no role in our proof.

Can variationality fail at order four for $D\ge3$, at quadratic order
in a weak-field expansion, or on a background with a Killing field?
Could an invertible local multiplier make the equations variational
without changing their solutions? In the vector case Deser
\cite[Sec.~4]{Weak} notes that a Lagrange multiplier can introduce
extra degrees of freedom. Can an equivalent action for
\eqref{eq:gravity} avoid them?

\paragraph{Funding.}
FEDER/AEI/MICINN supported both authors under grant
\mbox{PID2022-142024NB-I00} (SIGA).

\paragraph{Declaration of competing interests.}
The authors declare that they have no known competing financial
interests or personal relationships that could have appeared to
influence the work reported in this paper.

\newpage
\paragraph{Declaration of generative AI and AI-assisted technologies in the manuscript preparation process.}
The authors used ChatGPT (OpenAI, Astra~6.2 for the original draft and
GPT-6 for the revisions) to help develop and check the mathematical
arguments, check references and draft
and revise the text. Claude Fable~5.2 (Anthropic) was used to review
two successive drafts.
The authors have reviewed and edited the resulting material and take
full responsibility for the content of this article.

\begingroup
\small\raggedright
\phantomsection

\endgroup
\end{document}